\documentclass[floats,floatfix,showpacs,amssymb,prd,twocolumn,superscriptaddress,nofootinbib,nolongbibliography,reprint]{revtex4-2}

\usepackage[utf8]{inputenc}
\usepackage{graphicx,amssymb,amsmath,amsthm,amsfonts,epsfig,epsf,nccmath}
\usepackage[usenames,dvipsnames]{xcolor}
\usepackage{epstopdf}
\usepackage{bm}
\usepackage{dcolumn}
\usepackage{latexsym}
\usepackage{rotating}
\definecolor{linkcolor}{rgb}{0.0,0.3,0.5}
\usepackage{hyperref}
\hypersetup{
	colorlinks=true,
	linkcolor=linkcolor, 
	citecolor=linkcolor, 
	urlcolor=linkcolor  
}
\usepackage{longtable}

\usepackage{enumerate}
\usepackage{tensor,multirow}
\usepackage{mathtools}
\usepackage{url}
\usepackage{tikz,tikz-3dplot}
\usepackage[normalem]{ulem}
\usepackage{booktabs}
\usepackage{slashed}
\usepackage[scr=boondox]{mathalfa}
\usepackage{orcidlink}
\newcommand\prlsec[1]{\vspace{2mm}\noindent \textbf{\textit{#1}.}}
\renewcommand{\Re}{\operatorname{Re}}
\renewcommand{\Im}{\operatorname{Im}}

\begin{document}
\title{Universal spiral structure in the transition from black-hole ringdown to tail}

\author{Nishkal Rao$\,$\orcidlink{0009-0006-4551-7312}}
\email{nrao17@jh.edu}
\affiliation{William H. Miller III Department of Physics and Astronomy, Johns Hopkins University, 3400 North Charles Street, Baltimore, Maryland, 21218, USA}

\author{Nicholas Loutrel$\,$\orcidlink{0000-0002-1597-3281}}
\affiliation{Physical Review Letters, American Physical Society, Ridge, NY, 11961}

\author{Kyriakos Destounis$\,$\orcidlink{0000-0003-2997-088X}}
\affiliation{CENTRA, Departamento de F\'isica, Instituto Superior T\'ecnico -- IST, Universidade de Lisboa -- UL, Avenida Rovisco Pais 1, 1049-001 Lisboa, Portugal}
\affiliation{School of Applied Mathematical and Physical Sciences -- SEMFE, Physics Department, National Technical University of Athens -- Polytechnic Campus, Zografou 15772, Athens, Greece}

\author{Sizheng Ma$\,$\orcidlink{0000-0002-4645-453X}}
\affiliation{William H. Miller III Department of Physics and Astronomy, Johns Hopkins University, 3400 North Charles Street, Baltimore, Maryland, 21218, USA}

\author{Emanuele Berti$\,$\orcidlink{0000-0003-0751-5130}}
\affiliation{William H. Miller III Department of Physics and Astronomy, Johns Hopkins University, 3400 North Charles Street, Baltimore, Maryland, 21218, USA}

\author{Davide Gerosa$\,$\orcidlink{0000-0002-0933-3579}}
\affiliation{Dipartimento di Fisica ``G. Occhialini'', 
Universit\'a degli Studi di Milano-Bicocca, Piazza della Scienza 3, 20126 Milano, Italy}
\affiliation{INFN, Sezione di Milano-Bicocca, 
Piazza della Scienza 3, 20126 Milano, Italy}

\begin{abstract}
We study numerical relativity simulations of binary black hole mergers and find that the interplay between quasinormal mode ringdown and the late-time power-law tail results in a universal geometric signature: the time evolution of the waveform in the phase space spanned by the instantaneous frequency and its time derivative first traces an outward spiral emanating from the quasinormal mode frequency, and then an inward spiral toward the origin. We understand the origin of the double spiral in terms of a simple two-component waveform model, and we show that this spiral structure can be used to infer the power-law exponent of the tails from numerical relativity simulations.
\end{abstract}

\maketitle

\prlsec{Introduction} In general relativity, the merger of two black holes (BHs) results in a rotating (Kerr) BH remnant. According to perturbation theory, the remnant emits ``ringdown'' gravitational waves: a superposition of damped oscillations with characteristic complex frequencies, known as quasinormal modes (QNMs)~\cite{Kokkotas:1999bd,Berti:2009kk,Destounis:2023ruj,Berti:2025hly}. At sufficiently late times, a power-law tail dominates the signal~\cite{Price:1971fb,Price:1972pw,Gundlach:1993tp,Gundlach:1993tn}. Mathematically, the tail arises from a branch cut in the Green's function~\cite{Leaver:1986gd,Casals:2012ng}. Recent studies of numerical relativity (NR) merger waveforms find tails that decay more slowly than the asymptotic linear prediction~\cite{DeAmicis:2024eoy,Ma:2024hzq}. Analytical work attributes distinct decay laws to time-dependent backgrounds and to second-order sources~\cite{Okuzumi:2008ej,Cardoso:2024jme,Kehagias:2025xzm,Ling:2026ynd}, and shows that the pre-merger dynamics strongly enhances the intermediate-time tail, particularly for eccentric orbits~\cite{DeAmicis:2024not,Islam:2024vro,Ma:2024hzq,Islam:2025wci}.

\begin{figure*}[htp!]
    \centering
    \includegraphics[width=.985\textwidth]{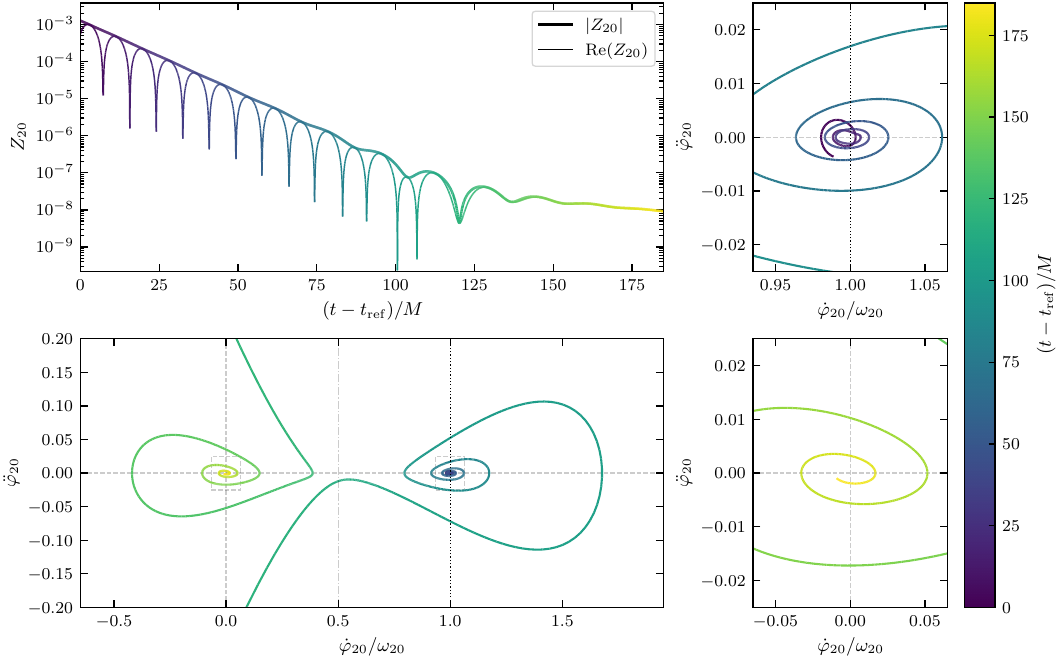}
    \caption{Example of attractor-repulsor spirals for the SXS simulation \texttt{SXS:BBH:3994}~\cite{Scheel:2025jct}. All curves are colored by increasing time $(t - t_{\rm ref})/M$. \textit{Top left}: $|Z_{20}|$ (thick) and $\Re(Z_{20})$, as defined in Eq.~\eqref{eq:effective}. \textit{Bottom left}: phase attractor-repulsor spiral, with arrows showing the direction of flow. The vertical dotted line marks the $(2,\,0)$ fundamental QNM frequency, while dashed lines intersect at the origin. Dashed boxes are two zoom-ins of the phase spirals (shown in the \textit{right} panels).}
    \label{fig:sxs}
\end{figure*}

Our goal is to identify some key properties of the complete post-merger waveform. During the crossover between ringdown and power-law decay, their relative amplitude and phase determine how they interfere with each other. By examining NR simulations, we show that this transition leaves a characteristic signature in the waveform phase $\varphi_{\ell m}$: the phase space spanned by the instantaneous frequency $\dot{\varphi}_{\ell m}$ and its time derivative $\ddot{\varphi}_{\ell m}$ exhibits a universal double-spiral structure (see Fig.~\ref{fig:sxs}). 

We first develop a simple two-component waveform model including QNMs and tails. Then we illustrate the main features of the double spiral in the $(2,\,0)$ mode of head-on NR mergers, and we use the model to infer effective power-law exponents from NR simulations. 

\begin{figure*}[htp!]
    \centering
    \includegraphics[width=.985\textwidth]{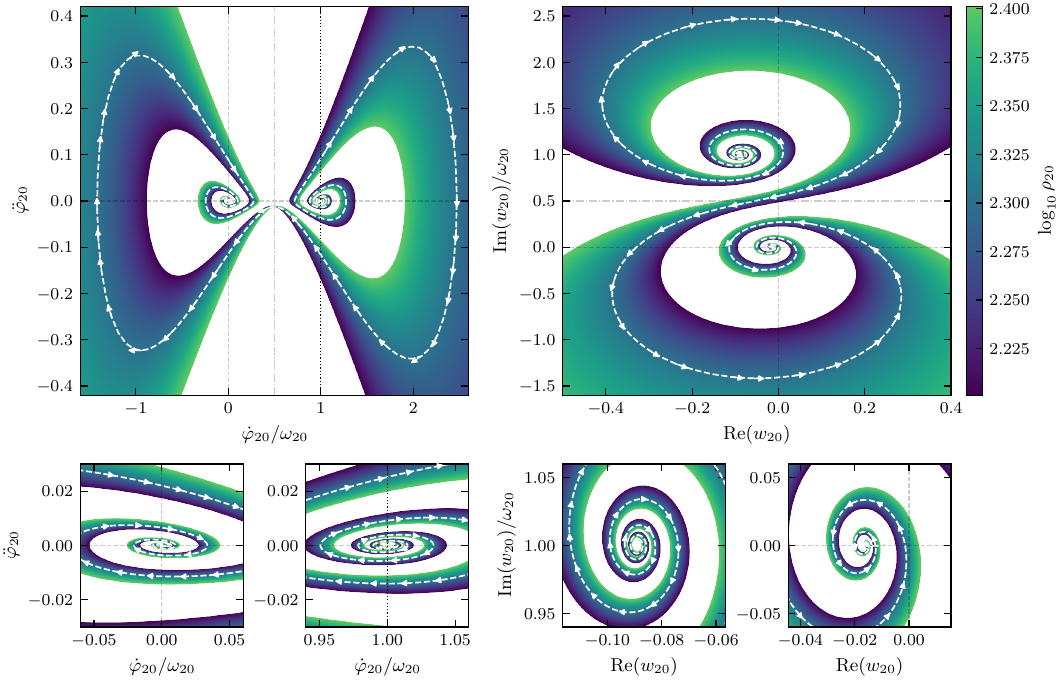}    
    \caption{Phase portraits of the effective waveform $Z_{20}$~\eqref{eq:effective}, for the real $(2,\,0)$ mode $\psi_{20}$ of Eq.~\eqref{eq:model}, with the QNM of the \texttt{SXS:BBH:3994} remnant, with $k_{\ell} = 4$. Shaded bands fill the region swept by trajectories with varying QNM amplitude $\rho_{20}$. The dashed curve is $\rho_{20} = 200$, with arrows giving the direction of time. \textit{Left}: $(\dot{\varphi}_{20},\, \ddot{\varphi}_{20}) = (\Im(w_{20}),\, \Im(\dot{w}_{20}))$. The trajectory begins at $(\omega_{20}, 0)$, each curve passes through $\dot{\varphi}_{20} = \omega_{20}/2$, and spirals into $(0,0)$. \textit{Right}: $w_{20} = \dot{Z}_{20}/Z_{20}$ spirals out of the repelling focus $\sigma_{20}$ and into the moving attracting focus $g_{20} \simeq -k_{\ell}/(t - t_{0})$, converging towards the origin at late times. The zoomed-in versions at the spiral focus are presented below each plot.}
    \label{fig:spiral-contour}
\end{figure*}
%

\prlsec{Post-merger model} The gravitational wave signal is encoded in a spin-weighted spherical harmonic decomposition of the Weyl scalar, $r\Psi_{4} = \sum_{\ell m}\psi_{\ell m}(t)\,{}_{-2}Y_{\ell m}$. We model it as follows
\begin{equation}\label{eq:model}
    \psi_{\ell m}(t) \!=\! \mathscr{N}_{\ell m}\!\!\left\{\!\Re\!\! \left[\rho_{\ell m} e^{-i\delta_{\ell m}} e^{\sigma_{\ell m} (t - t_{\rm ref})}\!\right] \!+\! \left(\!\frac{t \!-\! t_{0}}{t_{\rm ref} \!-\! t_{0}}\!\right)^{\!\!\!-k_{\ell m}}\!\!\right\}\!.
\end{equation}
We consider the post-merger signal from a reference time $t_{\rm ref}$ after the peak of $|\psi_{\ell m}(t)|$ chosen to be $t_{\rm ref} = 35M$, so that QNM overtones have decayed and can be neglected~\cite{London:2014cma,Carullo:2019flw,Giesler:2019uxc,MaganaZertuche:2021syq,Ma:2022wpv,Ma:2023cwe,Nee:2023osy,Carullo:2025oms}. Here $\sigma_{\ell m} = i\omega_{\ell m}-1/\tau_{\ell m}$, where $\omega_{\ell m}$ and $\tau_{\ell m}$ are the frequency and damping time of the fundamental QNM; $(\rho_{\ell m},\,\delta_{\ell m})$ are real QNM amplitudes and phases; and $(k_{\ell m},\,t_{0})$ denote the tail exponent and time origin, respectively. We will typically focus on real multipoles with $m = 0$, in which case $\mathscr{N}_{\ell m}$ is real, and we set $k_{\ell}=k_{\ell 0}$. For $m \neq 0$ , we can drop ``$\Re$'' in Eq.~\eqref{eq:model} and assume $\mathscr{N}_{\ell m}$ to be complex. The quantities $(\omega_{\ell m}, \tau_{\ell m})$ are determined by the mass and spin of the remnant BH, while $k_{\ell}$ is the dominant power-law Price tail exponent at late times~\cite{Price:1971fb,Gundlach:1993tp} and depends on the physical mechanism sourcing the tail~\cite{Ma:2024hzq}. 

For the real $m=0$ mode, we have contributions from both the QNM $\propto e^{\sigma_{\ell m} t}$ and its mirror mode $\propto e^{\bar{\sigma}_{\ell m}t}$. We remove the mirror mode with the time-domain counterpart of the rational filter of Ref.~\cite{Ma:2022wpv}
\begin{equation}\label{eq:effective}
    Z_{\ell m}(t) = |Z_{\ell m}| e^{i \varphi_{\ell m}} = \frac{1}{2i\omega_{\ell m}} \left[\dot{\psi}_{\ell m}(t) - \bar{\sigma}_{\ell m}\psi_{\ell m}(t)\right] \, ,
\end{equation}
applied to both the data and the model. When acting on our model~\eqref{eq:model}, the filter gives $Z_{\ell m} = Z^{Q}_{\ell m} + Z^{T}_{\ell m}$, with
\begin{equation}\label{eq:ZQZT}
    \begin{aligned}
        Z^{Q}_{\ell m} &= \frac{\mathscr{N}_{\ell m}}{2}\rho_{\ell m} e^{-i\delta_{\ell m}}e^{\sigma_{\ell m}(t-t_{\rm ref})} \, , \\
        Z^{T}_{\ell m} &= \frac{i\mathscr{N}_{\ell m}}{2\omega_{\ell m}}\left(\bar\sigma_{\ell m}+\frac{k_{\ell}}{t-t_{0}}\right)\left(\frac{t-t_{0}}{t_{\rm ref}-t_{0}}\right)^{-k_{\ell}} \, ,
    \end{aligned}
\end{equation}
where $Z^{T}_{\ell m}$ is the power-law tail component up to a factor $\bar{\sigma}_{\ell m} + k_{\ell}/(t-t_{0})$, which tends to $\bar{\sigma}_{\ell m}$ at late times. We also define the complex logarithmic derivative
\begin{equation}\label{eq:w}
    w_{\ell m} \equiv \frac{\dot{Z}_{\ell m}}{Z_{\ell m}} = \frac{d}{dt}\ln|Z_{\ell m}| + i\dot{\varphi}_{\ell m} \, ,
\end{equation}
such that $(\dot{\varphi}_{\ell m},\, \ddot{\varphi}_{\ell m}) = (\Im(w_{\ell m}), \Im(\dot{w}_{\ell m}))$.

The properties of the phase diagram are most striking when $(\dot{\varphi}_{\ell m},\,\ddot{\varphi}_{\ell m})$ is treated as a parametric curve. An example is shown in Fig.~\ref{fig:spiral-contour} for the $(\ell,\,m) = (2,\,0)$ mode, where the QNM parameters of the remnant (determined using the \texttt{pykerr} package~\cite{pykerr}) refer to the Simulating eXtreme Spacetimes (\texttt{SXS})~\cite{Scheel:2025jct} \texttt{SXS:BBH:3994} simulation shown in Fig.~\ref{fig:sxs}. Each curve in the left panel emanates from the fundamental QNM frequency $(\omega_{20},\,0)$, spirals outward, goes through a transition point such that $\dot{\varphi}_{20} = \omega_{20}/2$, and finally spirals into the origin of the plane. In the $w_{20}$ plane of the right panels, the same curve spirals out of $\Im(w_{20}) = \omega_{20}$ and then into the tail state close to the origin. As shown in Fig.~\ref{fig:sxs}, the same structure can be seen in the NR data.

\prlsec{Dynamical interpretation} For a real $m=0$ multipole, we define the complex QNM-to-tail ratio in the filtered waveform $\zeta_{\ell m}$, and the logarithmic derivative of the filtered tail $g_{\ell m}$ given by
\begin{equation}
    \zeta_{\ell m} \equiv Z^{Q}_{\ell m}/Z^{T}_{\ell m} \, , \qquad g_{\ell m} \equiv \dot{Z}^{T}_{\ell m}/Z^{T}_{\ell m} \, ,
\end{equation}
such that Eqs.~\eqref{eq:ZQZT} and~\eqref{eq:w} yield
\begin{equation}\label{eq:mobius}
    w_{\ell m} = \frac{\sigma_{\ell m}\zeta_{\ell m} + g_{\ell m}}{1 + \zeta_{\ell m}} \, .
\end{equation}
As the QNM damps relative to the slowly varying tail, $\zeta_{\ell m}$ winds toward zero along an approximately logarithmic spiral. At each time, Eq.~\eqref{eq:mobius} defines a M\"obius transformation~\cite{Kisil:2019cfm,MumfordWright:2002} that sends $\zeta_{\ell m} = \infty$ to the QNM state $w_{\ell m} = \sigma_{\ell m}$, and $\zeta_{\ell m} = 0$ to the tail state $w_{\ell m} = g_{\ell m}(t)$. Thus, $w_{\ell m}$ spirals away from $\sigma_{\ell m}$ during ringdown, and toward $g_{\ell m}(t)$ as the tail takes over. The phase portrait starts near $(\omega_{\ell m},\,0)$ and approaches the origin $(0,\,0)$ as $g_{\ell m}(t)$ tends to zero.

Applying $d/dt-\sigma_{\ell m}$ to $Z_{\ell m}$ cancels the QNM and leaves $Z_{\ell m}(w_{\ell m}-\sigma_{\ell m}) \propto (t-t_{0})^{-k_{\ell}}\xi_{\ell m}$, where $\xi_{\ell m} = [\tau_{\ell m}^{-1}-k_{\ell}/(t-t_{0})]^{2} + \omega_{\ell m}^{2} + k_{\ell}/(t-t_{0})^{2}$. Taking a logarithmic derivative gives the Riccati equation~\cite{Carinena:1998pun}
\begin{equation}\label{par:riccati}
    \dot{w}_{\ell m} = (\sigma_{\ell m} - w_{\ell m})(w_{\ell m} - \beta_{\ell m}) \, ,
\end{equation}
where $\beta_{\ell m} = -k_{\ell}/(t-t_{0}) + \dot{\xi}_{\ell m}/\xi_{\ell m}$. For a constant tail component ($k_{\ell}=0$), $\beta_{\ell m} = 0$. The QNM state $w_{\ell m} = \sigma_{\ell m}$ is an unstable (repelling) fixed point, and the tail state $w_{\ell m} = 0$ is a stable (attracting) fixed point~\cite{Strogatz:1994}, hence resulting in an attractor–repulsor pair.

Since $\beta_{\ell m}$ is real, the coefficient of $\Re(w_{\ell m})$ in $\Im(\dot{w}_{\ell m})$ is $\omega_{\ell m} - 2\dot{\varphi}_{\ell m}$. It vanishes at the half-frequency crossing $\dot{\varphi}_{\ell m}(t_{\times}) = \omega_{\ell m}/2$. Since $\dot{\xi}_{\ell m}/\xi_{\ell m} \sim \mathcal{O}[(t-t_{0})^{-2}]$, we have
\begin{equation}\label{eq:crossing_tail}
    \ddot{\varphi}_{\ell m}(t_{\times}) = -\frac{\omega_{\ell m}}{2} \left(\frac{1}{\tau_{\ell m}} - \frac{k_{\ell}}{t_{\times}-t_{0}}\right) + \mathcal{O}\left[(t_{\times}-t_{0})^{-2}\right] \, .
\end{equation}
The leading shift from the constant-component value $-\omega_{\ell m}/(2\tau_{\ell m})$ probes the local tail decay rate $k_{\ell}/(t_{\times}-t_{0})$. The relative QNM amplitude $\rho_{\ell m}$ and phase $\delta_{\ell m}$ enter through the crossing time. 

\begin{figure*}[htp!]
    \centering
    \includegraphics[width=.495\textwidth]{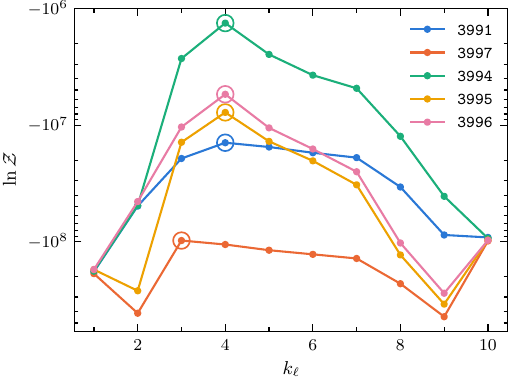}%
    \includegraphics[width=.495\textwidth]{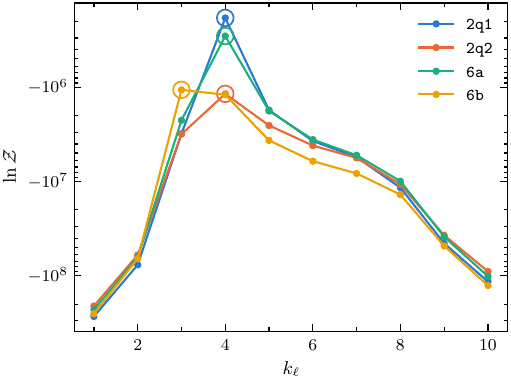}  
    \caption{Log-evidence $\ln\mathcal{Z}$, on a symmetric-logarithmic axis, as a function of the tail exponent $k_{\ell}$ in the $(2,\,0)$ multipole of the \texttt{SXS} (\textit{left}) and \texttt{CCM} (\textit{right}) simulations of Table~\ref{tab:sims}. Each point is an independent nested-sampling run at fixed $k_{\ell}$ with $(\log_{10}\rho_{20},\,\delta_{20},\,t_{0})$ free. Circles mark the maximum-evidence $k_{\ell}$ for each simulation, which is reported in Table~\ref{tab:sims}. Since the likelihood of Eq.~\eqref{eq:likelihood} carries no noise model, only the relative ordering of $\ln\mathcal{Z}$ with respect to $k_{\ell}$ is meaningful.}
    \label{fig:logz}
\end{figure*}
\begin{figure}
    \centering
    \includegraphics[width=.985\columnwidth]{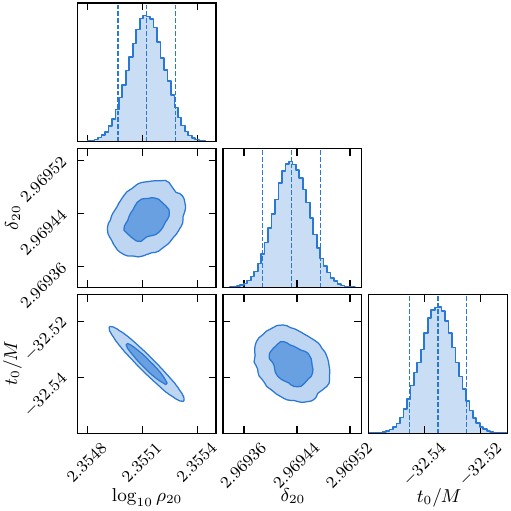}
    \caption{Posterior for the \texttt{SXS:BBH:3994} simulation with $k_{\ell} = 4$. The $\log_{10}\rho_{20}$--$t_{0}$ anticorrelation keeps the crossing time $t_{\times}$ fixed. The likelihood has no noise model, so the widths are not statistical uncertainties.}
    \label{fig:sxs_corner}
\end{figure}
\begin{table}
    \centering
    \footnotesize
    \caption{Merger simulations and tail parameters. \texttt{CCM} runs and their remnant properties are from Ref.~\cite{Ma:2024hzq}; \texttt{SXS} runs are from Ref.~\cite{DeAmicis:2024eoy}, with remnant properties from the \texttt{SXS} metadata. The listed value of $k_{\ell}$ maximizes the evidence (Fig.~\ref{fig:logz}); $t_{0}/M$ and $\log_{10}\rho_{20}$ are posterior medians at that $k_{\ell}$.}
    \label{tab:sims}
    \begin{tabular}{llcccccc}
        \toprule
        Run & Feature & $q$ & $M_{f}/M$ & $\chi_{f}$ & $k_{\ell}$ & $t_{0}/M$ & $\log_{10}\rho_{20}$ \\
        \midrule
        \texttt{CCM:2q1} & \multirow{2}{*}{Head-on} & $1$ & $0.99712$ & $\simeq0$ & $4$ & $-28.7$ & $2.32$ \\
        \texttt{CCM:2q2} & & $2$ & $0.99752$ & $\simeq0$ & $4$ & $-29.0$ & $2.33$ \\
        \texttt{CCM:6a} & \multirow{2}{*}{Quasi head-on} & $1$ & $0.99650$ & $0.259$ & $4$ & $-29.5$ & $2.31$ \\
        \texttt{CCM:6b} & & $1$ & $0.99340$ & $0.509$ & $3$ & $10.3$ & $1.71$ \\
        \midrule
        \texttt{SXS:BBH:3991} & \multirow{5}{*}{Head-on} & $1$ & $0.99935$ & $\simeq0$ & $4$ & $-29.3$ & $2.30$ \\
        \texttt{SXS:BBH:3997} & & $2$ & $0.99948$ & $\simeq0$ & $3$ & $19.8$ & $1.29$ \\
        \texttt{SXS:BBH:3994} & & $1$ & $0.99935$ & $\simeq0$ & $4$ & $-32.5$ & $2.36$ \\
        \texttt{SXS:BBH:3995} & & $1$ & $0.99936$ & $\simeq0$ & $4$ & $-36.0$ & $2.41$ \\
        \texttt{SXS:BBH:3996} & & $1$ & $0.99937$ & $\simeq0$ & $4$ & $-36.0$ & $2.42$ \\
        \bottomrule
    \end{tabular}
\end{table}

\prlsec{Inference of power-law tails} We now use the logarithmic-derivative representation underlying the spiral to fit the tail exponent in the $(2,\,0)$ mode of the Cauchy-characteristic matching (\texttt{CCM}) head-on BH merger simulations considered in Ref.~\cite{Ma:2024hzq}, and also in the \texttt{SXS} simulations of Ref.~\cite{DeAmicis:2024eoy} (see Table~\ref{tab:sims}). 

We use Eq.~\eqref{eq:effective} and fit the effective waveform $Z_{\ell m}$. We also introduce
\begin{equation}
    \mathcal{F}_{\ell m}(t) = \left(\ln\frac{Z_{\ell m}(t)}{Z_{\ell m}(t_{\rm ref})},\,w_{\ell m}(t),\,\dot{w}_{\ell m}(t)\right) \, ,
\end{equation}
where $\dot{w}_{\ell m}(t) = \ddot{Z}_{\ell m}(t)/Z_{\ell m}(t) - w_{\ell m}^{2}(t)$, and the normalization $\mathscr{N}_{\ell m}$ drops out of all quantities of interest.

We define the cumulative magnitude of each component of $\mathcal{F}_{\ell m}(t)$ as
\begin{equation}\label{eq:magnitude}
    s_{\ell m}^{j}(t) = \int_{t_{\rm ref}}^{t} dt' \left|\mathcal{F}_{\ell m}^{j}(t')\right| \, ,
\end{equation}
evaluated with the trapezoidal rule on the sampling grid $t_{i}$, such that the likelihood is given in terms of the residuals between the data $d_{\ell m}^{j}(t)$ and the model
\begin{equation}\label{eq:likelihood}
    \ln\mathcal{L} = -\frac{1}{2} \sum_{j} \lambda_{j} \sum_{i} \left[d_{\ell m}^{j}(t_{i}) - s_{\ell m}^{j}(t_{i})\right]^{2} \, .
\end{equation}
The quantities $\lambda_{0} = 1$ and $\lambda_{1,2} = \frac{1}{2}(D_{0}/D_{1,2})^{2}$, with $D_{j} \equiv d_{\ell m}^{j}(t_{\rm end})$, are chosen to give the three channels comparable weight. 

The likelihood carries no noise model, so $\ln\mathcal{L}$ ranks parameters and models, but its absolute value and the resulting posterior widths are not statistical errors. Data and model are both fitted in the range $t \in[35,\,400]M$. The \texttt{CCM} data are smoothed with a Gaussian of width $1 M$ before differentiation. We use the nested sampler \texttt{dynesty}~\cite{Speagle:2019ivv} to estimate the evidence $\mathcal{Z}$, the prior-weighted integral of the likelihood. Priors are uniform in $\log_{10}\rho_{\ell m} \in [-2,\,10]$, $t_{0} \in [-200,\,20]M$, and uniform and periodic in $\delta_{\ell m} \in [0,\,2\pi)$. We run the sampler separately at each integer $k_{\ell} \in \{1,\,\dots,\,10\}$, and select the $k_{\ell}$ that maximizes the evidence (see Fig.~\ref{fig:logz}). 

Because the likelihood has no noise scale, the evidences are not normalized, and we do not quote Bayes factors against the QNM-only model. We have validated this procedure by performing injections of the model~\eqref{eq:model} in which we varied $\log_{10}\rho_{20}$ and $k_{\ell}$, and we have tested that the maximum-evidence $k_{\ell}$ recovers the injected value in all cases. Our results for NR simulations are listed in Table~\ref{tab:sims}. The maximum-evidence posterior for the \texttt{SXS:BBH:3994} simulation is shown in Fig.~\ref{fig:sxs_corner}. 

Previous fits of $\psi_{20}$ in the \texttt{CCM} waveforms with a function of the form $A(t - t_{0})^{p}$ recover $p = -3.79$ for the equal-mass head-on collision, and $-3.75$ to $-3.51$ for the quasi head-on runs~\cite{Ma:2024hzq}. Reference~\cite{DeAmicis:2024eoy} measures the local exponent $p = 1 + d\ln|\dot{h}_{20}|/d\ln t$ of the \texttt{SXS} runs and finds $p\simeq-1.5$, i.e., $k_{\ell}=2-p\simeq3.5$. Our maximum-evidence exponent, $k_{\ell} = 4$ for the equal-mass head-on runs, is consistent with these studies. For the $q=2$ head-on run \texttt{SXS:BBH:3997} and for the quasi-head-on run \texttt{CCM:6b}, the evidence instead prefers $k_{\ell} = 3$, with $t_{0}$ close to $t_{\rm ref}$.

\prlsec{Conclusions} We have shown that the phase $\varphi_{20}$ of post-merger binary BH waveforms traces a double spiral in the $(\dot{\varphi}_{20},\, \ddot{\varphi}_{20})$ plane as the power-law tail becomes dominant over the fundamental QNM. The trajectory spirals out of the QNM frequency $(\omega_{20},\,0)$ and into the origin as the tail becomes dominant (see Fig.~\ref{fig:sxs}). 

Our phase-space approach gives a new, universal, and (in our opinion) elegant geometric interpretation of post-merger BH signals. The spirals are a ``magnifying lens'' into the transition between ringdown dominance and tail dominance, and they can be used to infer the late-time tail power-law exponents from NR data.

Across the \texttt{SXS} and \texttt{CCM} equal-mass, (quasi-)head-on runs listed in Table~\ref{tab:sims}, the preferred exponent over the fitted interval gives a slower decay than the linear Schwarzschild prediction $k_{\ell} = 6$ for generic compact initial data at future null infinity~\cite{Gundlach:1993tp,Ma:2024hzq}. It will be interesting to understand how this exponent depends on the binary mass ratio and on the remnant BH spin, but this is beyond the scope of our work.

\prlsec{Data availability} The \texttt{CCM}~\cite{Ma:2024hzq} and the \texttt{SXS}~\cite{Scheel:2025jct} waveforms used in this work are publicly available. 

\prlsec{Acknowledgments}
We thank Andrea Maselli and Costantino Pacilio for discussions.
N.R. and E.B. are supported by NSF Grants No.~AST-2606672, No.~PHY-2513337, No.~PHY-090003, and No.~PHY-20043, by the Simons Foundation [MPS-SIP-00001698, E.B.], and by the Simons Foundation International [SFI-MPS-BH-00012593-02]. This project has received funding from the European Union’s Horizon Europe research and innovation programme under the Marie Skłodowska-Curie Staﬀ Exchanges grant agreement No.~101299389 (STRONG). Part of this work was carried out at the Advanced Research Computing at Hopkins (ARCH) core facility (\url{https://www.arch.jhu.edu/}), which is supported by the NSF Grant No. OAC-1920103.
K.D. acknowledges financial support provided by FCT--Funda\c{c}\~ao para a Ci\^encia e a Tecnologia, I.P., under the Scientific Employment Stimulus -- Individual Call -- Grant No.~2023.07417.CEECIND/CP2830/CT0008. K.D. thanks the Funda\c{c}\~ao para a Ci\^encia e Tecnologia (FCT), Portugal, for the financial support to the Center for Astrophysics and Gravitation (CENTRA/IST/ULisboa) through grant No.~UID/PRR/00099/2025 and grant No.~UID/00099/2025. K.D. also acknowledges funding from the European Union's Horizon MSCA-2022 research and innovation programme ``Einstein Waves'' under grant agreement No.~101131233.
S.M. was supported by NASA through the NASA Hubble Fellowship grant No.~HST-HF2-51611.001, awarded by the Space Telescope Science Institute, which is operated by the Association of Universities for Research in Astronomy, Inc., for NASA, under contract NAS5-26555.
D.G. is supported by ERC Starting Grant No.~945155--GWmining, Cariplo Foundation Grant No.~2021-0555,  Italian-French University (UIF/UFI) Grant No.~2025-C3-386, MUR Grant ``Progetto Dipartimenti di Eccellenza 2023-2027'' (BiCoQ), MUR Young Researchers Grant No. SOE2024-0000125, and the INFN TEONGRAV initiative.

\bibliography{refs}

\begin{thebibliography}{43}%
\makeatletter
\providecommand \@ifxundefined [1]{%
 \@ifx{#1\undefined}
}%
\providecommand \@ifnum [1]{%
 \ifnum #1\expandafter \@firstoftwo
 \else \expandafter \@secondoftwo
 \fi
}%
\providecommand \@ifx [1]{%
 \ifx #1\expandafter \@firstoftwo
 \else \expandafter \@secondoftwo
 \fi
}%
\providecommand \natexlab [1]{#1}%
\providecommand \enquote  [1]{``#1''}%
\providecommand \bibnamefont  [1]{#1}%
\providecommand \bibfnamefont [1]{#1}%
\providecommand \citenamefont [1]{#1}%
\providecommand \href@noop [0]{\@secondoftwo}%
\providecommand \href [0]{\begingroup \@sanitize@url \@href}%
\providecommand \@href[1]{\@@startlink{#1}\@@href}%
\providecommand \@@href[1]{\endgroup#1\@@endlink}%
\providecommand \@sanitize@url [0]{\catcode `\\12\catcode `\$12\catcode `\&12\catcode `\#12\catcode `\^12\catcode `\_12\catcode `\%12\relax}%
\providecommand \@@startlink[1]{}%
\providecommand \@@endlink[0]{}%
\providecommand \url  [0]{\begingroup\@sanitize@url \@url }%
\providecommand \@url [1]{\endgroup\@href {#1}{\urlprefix }}%
\providecommand \urlprefix  [0]{URL }%
\providecommand \Eprint [0]{\href }%
\providecommand \doibase [0]{https://doi.org/}%
\providecommand \selectlanguage [0]{\@gobble}%
\providecommand \bibinfo  [0]{\@secondoftwo}%
\providecommand \bibfield  [0]{\@secondoftwo}%
\providecommand \translation [1]{[#1]}%
\providecommand \BibitemOpen [0]{}%
\providecommand \bibitemStop [0]{}%
\providecommand \bibitemNoStop [0]{.\EOS\space}%
\providecommand \EOS [0]{\spacefactor3000\relax}%
\providecommand \BibitemShut  [1]{\csname bibitem#1\endcsname}%
\let\auto@bib@innerbib\@empty
\bibitem [{\citenamefont {Kokkotas}\ and\ \citenamefont {Schmidt}(1999)}]{Kokkotas:1999bd}%
  \BibitemOpen
  \bibfield  {author} {\bibinfo {author} {\bibfnamefont {K.~D.}\ \bibnamefont {Kokkotas}}\ and\ \bibinfo {author} {\bibfnamefont {B.~G.}\ \bibnamefont {Schmidt}},\ }\href {https://doi.org/10.12942/lrr-1999-2} {\bibfield  {journal} {\bibinfo  {journal} {Living Rev. Relativ.}\ }\textbf {\bibinfo {volume} {2}},\ \bibinfo {pages} {2} (\bibinfo {year} {1999})},\ \Eprint {https://arxiv.org/abs/gr-qc/9909058} {arXiv:gr-qc/9909058} \BibitemShut {NoStop}%
\bibitem [{\citenamefont {Berti}\ \emph {et~al.}(2009)\citenamefont {Berti}, \citenamefont {Cardoso},\ and\ \citenamefont {Starinets}}]{Berti:2009kk}%
  \BibitemOpen
  \bibfield  {author} {\bibinfo {author} {\bibfnamefont {E.}~\bibnamefont {Berti}}, \bibinfo {author} {\bibfnamefont {V.}~\bibnamefont {Cardoso}},\ and\ \bibinfo {author} {\bibfnamefont {A.~O.}\ \bibnamefont {Starinets}},\ }\href {https://doi.org/10.1088/0264-9381/26/16/163001} {\bibfield  {journal} {\bibinfo  {journal} {Class. Quantum Grav.}\ }\textbf {\bibinfo {volume} {26}},\ \bibinfo {pages} {163001} (\bibinfo {year} {2009})},\ \Eprint {https://arxiv.org/abs/0905.2975} {arXiv:0905.2975} \BibitemShut {NoStop}%
\bibitem [{\citenamefont {Destounis}\ and\ \citenamefont {Duque}(2024)}]{Destounis:2023ruj}%
  \BibitemOpen
  \bibfield  {author} {\bibinfo {author} {\bibfnamefont {K.}~\bibnamefont {Destounis}}\ and\ \bibinfo {author} {\bibfnamefont {F.}~\bibnamefont {Duque}},\ }in\ \href {https://doi.org/10.1007/978-3-031-55098-0_6} {\emph {\bibinfo {booktitle} {Compact Objects in the Universe}}},\ \bibinfo {editor} {edited by\ \bibinfo {editor} {\bibfnamefont {E.}~\bibnamefont {Papantonopoulos}}\ and\ \bibinfo {editor} {\bibfnamefont {N.}~\bibnamefont {Mavromatos}}}\ (\bibinfo  {publisher} {Springer},\ \bibinfo {year} {2024})\ pp.\ \bibinfo {pages} {155--202},\ \Eprint {https://arxiv.org/abs/2308.16227} {arXiv:2308.16227 [gr-qc]} \BibitemShut {NoStop}%
\bibitem [{\citenamefont {Berti}\ \emph {et~al.}(2026)\citenamefont {Berti}, \citenamefont {Cardoso}, \citenamefont {Carullo} \emph {et~al.}}]{Berti:2025hly}%
  \BibitemOpen
  \bibfield  {author} {\bibinfo {author} {\bibfnamefont {E.}~\bibnamefont {Berti}}, \bibinfo {author} {\bibfnamefont {V.}~\bibnamefont {Cardoso}}, \bibinfo {author} {\bibfnamefont {G.}~\bibnamefont {Carullo}}, \emph {et~al.},\ }\href {https://doi.org/10.1088/1361-6382/ae59e2} {\bibfield  {journal} {\bibinfo  {journal} {Class. Quantum Grav.}\ }\textbf {\bibinfo {volume} {43}},\ \bibinfo {pages} {123001} (\bibinfo {year} {2026})},\ \Eprint {https://arxiv.org/abs/2505.23895} {arXiv:2505.23895} \BibitemShut {NoStop}%
\bibitem [{\citenamefont {Price}(1972{\natexlab{a}})}]{Price:1971fb}%
  \BibitemOpen
  \bibfield  {author} {\bibinfo {author} {\bibfnamefont {R.~H.}\ \bibnamefont {Price}},\ }\href {https://doi.org/10.1103/PhysRevD.5.2419} {\bibfield  {journal} {\bibinfo  {journal} {Phys. Rev. D}\ }\textbf {\bibinfo {volume} {5}},\ \bibinfo {pages} {2419} (\bibinfo {year} {1972}{\natexlab{a}})}\BibitemShut {NoStop}%
\bibitem [{\citenamefont {Price}(1972{\natexlab{b}})}]{Price:1972pw}%
  \BibitemOpen
  \bibfield  {author} {\bibinfo {author} {\bibfnamefont {R.~H.}\ \bibnamefont {Price}},\ }\href {https://doi.org/10.1103/PhysRevD.5.2439} {\bibfield  {journal} {\bibinfo  {journal} {Phys. Rev. D}\ }\textbf {\bibinfo {volume} {5}},\ \bibinfo {pages} {2439} (\bibinfo {year} {1972}{\natexlab{b}})}\BibitemShut {NoStop}%
\bibitem [{\citenamefont {Gundlach}\ \emph {et~al.}(1994{\natexlab{a}})\citenamefont {Gundlach}, \citenamefont {Price},\ and\ \citenamefont {Pullin}}]{Gundlach:1993tp}%
  \BibitemOpen
  \bibfield  {author} {\bibinfo {author} {\bibfnamefont {C.}~\bibnamefont {Gundlach}}, \bibinfo {author} {\bibfnamefont {R.~H.}\ \bibnamefont {Price}},\ and\ \bibinfo {author} {\bibfnamefont {J.}~\bibnamefont {Pullin}},\ }\href {https://doi.org/10.1103/PhysRevD.49.883} {\bibfield  {journal} {\bibinfo  {journal} {Phys. Rev. D}\ }\textbf {\bibinfo {volume} {49}},\ \bibinfo {pages} {883} (\bibinfo {year} {1994}{\natexlab{a}})},\ \Eprint {https://arxiv.org/abs/gr-qc/9307009} {arXiv:gr-qc/9307009} \BibitemShut {NoStop}%
\bibitem [{\citenamefont {Gundlach}\ \emph {et~al.}(1994{\natexlab{b}})\citenamefont {Gundlach}, \citenamefont {Price},\ and\ \citenamefont {Pullin}}]{Gundlach:1993tn}%
  \BibitemOpen
  \bibfield  {author} {\bibinfo {author} {\bibfnamefont {C.}~\bibnamefont {Gundlach}}, \bibinfo {author} {\bibfnamefont {R.~H.}\ \bibnamefont {Price}},\ and\ \bibinfo {author} {\bibfnamefont {J.}~\bibnamefont {Pullin}},\ }\href {https://doi.org/10.1103/PhysRevD.49.890} {\bibfield  {journal} {\bibinfo  {journal} {Phys. Rev. D}\ }\textbf {\bibinfo {volume} {49}},\ \bibinfo {pages} {890} (\bibinfo {year} {1994}{\natexlab{b}})},\ \Eprint {https://arxiv.org/abs/gr-qc/9307010} {arXiv:gr-qc/9307010} \BibitemShut {NoStop}%
\bibitem [{\citenamefont {Leaver}(1986)}]{Leaver:1986gd}%
  \BibitemOpen
  \bibfield  {author} {\bibinfo {author} {\bibfnamefont {E.~W.}\ \bibnamefont {Leaver}},\ }\href {https://doi.org/10.1103/PhysRevD.34.384} {\bibfield  {journal} {\bibinfo  {journal} {Phys. Rev. D}\ }\textbf {\bibinfo {volume} {34}},\ \bibinfo {pages} {384} (\bibinfo {year} {1986})}\BibitemShut {NoStop}%
\bibitem [{\citenamefont {Casals}\ and\ \citenamefont {Ottewill}(2013)}]{Casals:2012ng}%
  \BibitemOpen
  \bibfield  {author} {\bibinfo {author} {\bibfnamefont {M.}~\bibnamefont {Casals}}\ and\ \bibinfo {author} {\bibfnamefont {A.~C.}\ \bibnamefont {Ottewill}},\ }\href {https://doi.org/10.1103/PhysRevD.87.064010} {\bibfield  {journal} {\bibinfo  {journal} {Phys. Rev. D}\ }\textbf {\bibinfo {volume} {87}},\ \bibinfo {pages} {064010} (\bibinfo {year} {2013})},\ \Eprint {https://arxiv.org/abs/1210.0519} {arXiv:1210.0519 [gr-qc]} \BibitemShut {NoStop}%
\bibitem [{\citenamefont {De~Amicis}\ \emph {et~al.}(2025)\citenamefont {De~Amicis}, \citenamefont {R{\"u}ter}, \citenamefont {Carullo} \emph {et~al.}}]{DeAmicis:2024eoy}%
  \BibitemOpen
  \bibfield  {author} {\bibinfo {author} {\bibfnamefont {M.}~\bibnamefont {De~Amicis}}, \bibinfo {author} {\bibfnamefont {H.}~\bibnamefont {R{\"u}ter}}, \bibinfo {author} {\bibfnamefont {G.}~\bibnamefont {Carullo}}, \emph {et~al.},\ }\href {https://doi.org/10.1103/2brx-xnyr} {\bibfield  {journal} {\bibinfo  {journal} {Phys. Rev. Lett.}\ }\textbf {\bibinfo {volume} {135}},\ \bibinfo {pages} {171401} (\bibinfo {year} {2025})},\ \Eprint {https://arxiv.org/abs/2412.06887} {arXiv:2412.06887} \BibitemShut {NoStop}%
\bibitem [{\citenamefont {Ma}\ \emph {et~al.}(2025)\citenamefont {Ma}, \citenamefont {Scheel}, \citenamefont {Moxon}, \citenamefont {Nelli}, \citenamefont {Deppe}, \citenamefont {Kidder}, \citenamefont {Throwe},\ and\ \citenamefont {Vu}}]{Ma:2024hzq}%
  \BibitemOpen
  \bibfield  {author} {\bibinfo {author} {\bibfnamefont {S.}~\bibnamefont {Ma}}, \bibinfo {author} {\bibfnamefont {M.~A.}\ \bibnamefont {Scheel}}, \bibinfo {author} {\bibfnamefont {J.}~\bibnamefont {Moxon}}, \bibinfo {author} {\bibfnamefont {K.~C.}\ \bibnamefont {Nelli}}, \bibinfo {author} {\bibfnamefont {N.}~\bibnamefont {Deppe}}, \bibinfo {author} {\bibfnamefont {L.~E.}\ \bibnamefont {Kidder}}, \bibinfo {author} {\bibfnamefont {W.}~\bibnamefont {Throwe}},\ and\ \bibinfo {author} {\bibfnamefont {N.~L.}\ \bibnamefont {Vu}},\ }\href {https://doi.org/10.1103/jd26-8q5w} {\bibfield  {journal} {\bibinfo  {journal} {Phys. Rev. D}\ }\textbf {\bibinfo {volume} {112}},\ \bibinfo {pages} {024003} (\bibinfo {year} {2025})},\ \Eprint {https://arxiv.org/abs/2412.06906} {arXiv:2412.06906} \BibitemShut {NoStop}%
\bibitem [{\citenamefont {Okuzumi}\ \emph {et~al.}(2008)\citenamefont {Okuzumi}, \citenamefont {Ioka},\ and\ \citenamefont {Sakagami}}]{Okuzumi:2008ej}%
  \BibitemOpen
  \bibfield  {author} {\bibinfo {author} {\bibfnamefont {S.}~\bibnamefont {Okuzumi}}, \bibinfo {author} {\bibfnamefont {K.}~\bibnamefont {Ioka}},\ and\ \bibinfo {author} {\bibfnamefont {M.-a.}\ \bibnamefont {Sakagami}},\ }\href {https://doi.org/10.1103/PhysRevD.77.124018} {\bibfield  {journal} {\bibinfo  {journal} {Phys. Rev. D}\ }\textbf {\bibinfo {volume} {77}},\ \bibinfo {pages} {124018} (\bibinfo {year} {2008})},\ \Eprint {https://arxiv.org/abs/0803.0501} {arXiv:0803.0501 [gr-qc]} \BibitemShut {NoStop}%
\bibitem [{\citenamefont {Cardoso}\ \emph {et~al.}(2024)\citenamefont {Cardoso}, \citenamefont {Carullo}, \citenamefont {De~Amicis}, \citenamefont {Duque}, \citenamefont {Katagiri}, \citenamefont {Pereniguez}, \citenamefont {Redondo-Yuste}, \citenamefont {Spieksma},\ and\ \citenamefont {Zhong}}]{Cardoso:2024jme}%
  \BibitemOpen
  \bibfield  {author} {\bibinfo {author} {\bibfnamefont {V.}~\bibnamefont {Cardoso}}, \bibinfo {author} {\bibfnamefont {G.}~\bibnamefont {Carullo}}, \bibinfo {author} {\bibfnamefont {M.}~\bibnamefont {De~Amicis}}, \bibinfo {author} {\bibfnamefont {F.}~\bibnamefont {Duque}}, \bibinfo {author} {\bibfnamefont {T.}~\bibnamefont {Katagiri}}, \bibinfo {author} {\bibfnamefont {D.}~\bibnamefont {Pereniguez}}, \bibinfo {author} {\bibfnamefont {J.}~\bibnamefont {Redondo-Yuste}}, \bibinfo {author} {\bibfnamefont {T.~F.~M.}\ \bibnamefont {Spieksma}},\ and\ \bibinfo {author} {\bibfnamefont {Z.}~\bibnamefont {Zhong}},\ }\href {https://doi.org/10.1103/PhysRevD.109.L121502} {\bibfield  {journal} {\bibinfo  {journal} {Phys. Rev. D}\ }\textbf {\bibinfo {volume} {109}},\ \bibinfo {pages} {L121502} (\bibinfo {year} {2024})},\ \Eprint {https://arxiv.org/abs/2405.12290} {arXiv:2405.12290 [gr-qc]} \BibitemShut {NoStop}%
\bibitem [{\citenamefont {Kehagias}\ and\ \citenamefont {Riotto}(2025)}]{Kehagias:2025xzm}%
  \BibitemOpen
  \bibfield  {author} {\bibinfo {author} {\bibfnamefont {A.}~\bibnamefont {Kehagias}}\ and\ \bibinfo {author} {\bibfnamefont {A.}~\bibnamefont {Riotto}},\ }\href {https://doi.org/10.1103/j5fw-w3xc} {\bibfield  {journal} {\bibinfo  {journal} {Phys. Rev. D}\ }\textbf {\bibinfo {volume} {112}},\ \bibinfo {pages} {024023} (\bibinfo {year} {2025})},\ \Eprint {https://arxiv.org/abs/2504.06224} {arXiv:2504.06224 [gr-qc]} \BibitemShut {NoStop}%
\bibitem [{\citenamefont {Ling}\ and\ \citenamefont {Wong}(2026)}]{Ling:2026ynd}%
  \BibitemOpen
  \bibfield  {author} {\bibinfo {author} {\bibfnamefont {S.}~\bibnamefont {Ling}}\ and\ \bibinfo {author} {\bibfnamefont {S.~S.~C.}\ \bibnamefont {Wong}},\ }\href {https://doi.org/10.1103/b44t-dlb7} {\bibfield  {journal} {\bibinfo  {journal} {Phys. Rev. D}\ }\textbf {\bibinfo {volume} {114}},\ \bibinfo {pages} {064092} (\bibinfo {year} {2026})},\ \Eprint {https://arxiv.org/abs/2603.20379} {arXiv:2603.20379 [gr-qc]} \BibitemShut {NoStop}%
\bibitem [{\citenamefont {De~Amicis}\ \emph {et~al.}(2024)\citenamefont {De~Amicis}, \citenamefont {Albanesi},\ and\ \citenamefont {Carullo}}]{DeAmicis:2024not}%
  \BibitemOpen
  \bibfield  {author} {\bibinfo {author} {\bibfnamefont {M.}~\bibnamefont {De~Amicis}}, \bibinfo {author} {\bibfnamefont {S.}~\bibnamefont {Albanesi}},\ and\ \bibinfo {author} {\bibfnamefont {G.}~\bibnamefont {Carullo}},\ }\href {https://doi.org/10.1103/PhysRevD.110.104005} {\bibfield  {journal} {\bibinfo  {journal} {Phys. Rev. D}\ }\textbf {\bibinfo {volume} {110}},\ \bibinfo {pages} {104005} (\bibinfo {year} {2024})},\ \Eprint {https://arxiv.org/abs/2406.17018} {arXiv:2406.17018 [gr-qc]} \BibitemShut {NoStop}%
\bibitem [{\citenamefont {Islam}\ \emph {et~al.}(2025)\citenamefont {Islam}, \citenamefont {Faggioli}, \citenamefont {Khanna}, \citenamefont {Field}, \citenamefont {van~de Meent},\ and\ \citenamefont {Buonanno}}]{Islam:2024vro}%
  \BibitemOpen
  \bibfield  {author} {\bibinfo {author} {\bibfnamefont {T.}~\bibnamefont {Islam}}, \bibinfo {author} {\bibfnamefont {G.}~\bibnamefont {Faggioli}}, \bibinfo {author} {\bibfnamefont {G.}~\bibnamefont {Khanna}}, \bibinfo {author} {\bibfnamefont {S.~E.}\ \bibnamefont {Field}}, \bibinfo {author} {\bibfnamefont {M.}~\bibnamefont {van~de Meent}},\ and\ \bibinfo {author} {\bibfnamefont {A.}~\bibnamefont {Buonanno}},\ }\href {https://doi.org/10.1103/191t-5svc} {\bibfield  {journal} {\bibinfo  {journal} {Phys. Rev. D}\ }\textbf {\bibinfo {volume} {112}},\ \bibinfo {pages} {024061} (\bibinfo {year} {2025})},\ \Eprint {https://arxiv.org/abs/2407.04682} {arXiv:2407.04682 [gr-qc]} \BibitemShut {NoStop}%
\bibitem [{\citenamefont {Islam}\ \emph {et~al.}(2026)\citenamefont {Islam}, \citenamefont {Faggioli},\ and\ \citenamefont {Khanna}}]{Islam:2025wci}%
  \BibitemOpen
  \bibfield  {author} {\bibinfo {author} {\bibfnamefont {T.}~\bibnamefont {Islam}}, \bibinfo {author} {\bibfnamefont {G.}~\bibnamefont {Faggioli}},\ and\ \bibinfo {author} {\bibfnamefont {G.}~\bibnamefont {Khanna}},\ }\href {https://doi.org/10.1103/5pfc-rnl4} {\bibfield  {journal} {\bibinfo  {journal} {Phys. Rev. D}\ }\textbf {\bibinfo {volume} {113}},\ \bibinfo {pages} {124025} (\bibinfo {year} {2026})},\ \Eprint {https://arxiv.org/abs/2511.21898} {arXiv:2511.21898 [gr-qc]} \BibitemShut {NoStop}%
\bibitem [{\citenamefont {Scheel}\ \emph {et~al.}(2025)\citenamefont {Scheel} \emph {et~al.}}]{Scheel:2025jct}%
  \BibitemOpen
  \bibfield  {author} {\bibinfo {author} {\bibfnamefont {M.~A.}\ \bibnamefont {Scheel}} \emph {et~al.},\ }\href {https://doi.org/10.1088/1361-6382/adfd34} {\bibfield  {journal} {\bibinfo  {journal} {Class. Quantum Grav.}\ }\textbf {\bibinfo {volume} {42}},\ \bibinfo {pages} {195017} (\bibinfo {year} {2025})},\ \Eprint {https://arxiv.org/abs/2505.13378} {arXiv:2505.13378 [gr-qc]} \BibitemShut {NoStop}%
\bibitem [{\citenamefont {London}\ \emph {et~al.}(2014)\citenamefont {London}, \citenamefont {Shoemaker},\ and\ \citenamefont {Healy}}]{London:2014cma}%
  \BibitemOpen
  \bibfield  {author} {\bibinfo {author} {\bibfnamefont {L.}~\bibnamefont {London}}, \bibinfo {author} {\bibfnamefont {D.}~\bibnamefont {Shoemaker}},\ and\ \bibinfo {author} {\bibfnamefont {J.}~\bibnamefont {Healy}},\ }\href {https://doi.org/10.1103/PhysRevD.90.124032} {\bibfield  {journal} {\bibinfo  {journal} {Phys. Rev. D}\ }\textbf {\bibinfo {volume} {90}},\ \bibinfo {pages} {124032} (\bibinfo {year} {2014})},\ \bibinfo {note} {[Erratum: Phys.Rev.D 94, 069902 (2016)]},\ \Eprint {https://arxiv.org/abs/1404.3197} {arXiv:1404.3197 [gr-qc]} \BibitemShut {NoStop}%
\bibitem [{\citenamefont {Carullo}\ \emph {et~al.}(2019)\citenamefont {Carullo}, \citenamefont {Del~Pozzo},\ and\ \citenamefont {Veitch}}]{Carullo:2019flw}%
  \BibitemOpen
  \bibfield  {author} {\bibinfo {author} {\bibfnamefont {G.}~\bibnamefont {Carullo}}, \bibinfo {author} {\bibfnamefont {W.}~\bibnamefont {Del~Pozzo}},\ and\ \bibinfo {author} {\bibfnamefont {J.}~\bibnamefont {Veitch}},\ }\href {https://doi.org/10.1103/PhysRevD.99.123029} {\bibfield  {journal} {\bibinfo  {journal} {Phys. Rev. D}\ }\textbf {\bibinfo {volume} {99}},\ \bibinfo {pages} {123029} (\bibinfo {year} {2019})},\ \bibinfo {note} {[Erratum: Phys.Rev.D 100, 089903 (2019)]},\ \Eprint {https://arxiv.org/abs/1902.07527} {arXiv:1902.07527 [gr-qc]} \BibitemShut {NoStop}%
\bibitem [{\citenamefont {Giesler}\ \emph {et~al.}(2019)\citenamefont {Giesler}, \citenamefont {Isi}, \citenamefont {Scheel},\ and\ \citenamefont {Teukolsky}}]{Giesler:2019uxc}%
  \BibitemOpen
  \bibfield  {author} {\bibinfo {author} {\bibfnamefont {M.}~\bibnamefont {Giesler}}, \bibinfo {author} {\bibfnamefont {M.}~\bibnamefont {Isi}}, \bibinfo {author} {\bibfnamefont {M.~A.}\ \bibnamefont {Scheel}},\ and\ \bibinfo {author} {\bibfnamefont {S.}~\bibnamefont {Teukolsky}},\ }\href {https://doi.org/10.1103/PhysRevX.9.041060} {\bibfield  {journal} {\bibinfo  {journal} {Phys. Rev. X}\ }\textbf {\bibinfo {volume} {9}},\ \bibinfo {pages} {041060} (\bibinfo {year} {2019})},\ \Eprint {https://arxiv.org/abs/1903.08284} {arXiv:1903.08284 [gr-qc]} \BibitemShut {NoStop}%
\bibitem [{\citenamefont {Maga{\~n}a~Zertuche}\ \emph {et~al.}(2022)\citenamefont {Maga{\~n}a~Zertuche} \emph {et~al.}}]{MaganaZertuche:2021syq}%
  \BibitemOpen
  \bibfield  {author} {\bibinfo {author} {\bibfnamefont {L.}~\bibnamefont {Maga{\~n}a~Zertuche}} \emph {et~al.},\ }\href {https://doi.org/10.1103/PhysRevD.105.104015} {\bibfield  {journal} {\bibinfo  {journal} {Phys. Rev. D}\ }\textbf {\bibinfo {volume} {105}},\ \bibinfo {pages} {104015} (\bibinfo {year} {2022})},\ \Eprint {https://arxiv.org/abs/2110.15922} {arXiv:2110.15922 [gr-qc]} \BibitemShut {NoStop}%
\bibitem [{\citenamefont {Ma}\ \emph {et~al.}(2022)\citenamefont {Ma}, \citenamefont {Mitman}, \citenamefont {Sun}, \citenamefont {Deppe}, \citenamefont {H{\'e}bert}, \citenamefont {Kidder}, \citenamefont {Moxon}, \citenamefont {Throwe}, \citenamefont {Vu},\ and\ \citenamefont {Chen}}]{Ma:2022wpv}%
  \BibitemOpen
  \bibfield  {author} {\bibinfo {author} {\bibfnamefont {S.}~\bibnamefont {Ma}}, \bibinfo {author} {\bibfnamefont {K.}~\bibnamefont {Mitman}}, \bibinfo {author} {\bibfnamefont {L.}~\bibnamefont {Sun}}, \bibinfo {author} {\bibfnamefont {N.}~\bibnamefont {Deppe}}, \bibinfo {author} {\bibfnamefont {F.}~\bibnamefont {H{\'e}bert}}, \bibinfo {author} {\bibfnamefont {L.~E.}\ \bibnamefont {Kidder}}, \bibinfo {author} {\bibfnamefont {J.}~\bibnamefont {Moxon}}, \bibinfo {author} {\bibfnamefont {W.}~\bibnamefont {Throwe}}, \bibinfo {author} {\bibfnamefont {N.~L.}\ \bibnamefont {Vu}},\ and\ \bibinfo {author} {\bibfnamefont {Y.}~\bibnamefont {Chen}},\ }\href {https://doi.org/10.1103/PhysRevD.106.084036} {\bibfield  {journal} {\bibinfo  {journal} {Phys. Rev. D}\ }\textbf {\bibinfo {volume} {106}},\ \bibinfo {pages} {084036} (\bibinfo {year} {2022})},\ \Eprint {https://arxiv.org/abs/2207.10870} {arXiv:2207.10870 [gr-qc]} \BibitemShut {NoStop}%
\bibitem [{\citenamefont {Ma}\ \emph {et~al.}(2023)\citenamefont {Ma}, \citenamefont {Sun},\ and\ \citenamefont {Chen}}]{Ma:2023cwe}%
  \BibitemOpen
  \bibfield  {author} {\bibinfo {author} {\bibfnamefont {S.}~\bibnamefont {Ma}}, \bibinfo {author} {\bibfnamefont {L.}~\bibnamefont {Sun}},\ and\ \bibinfo {author} {\bibfnamefont {Y.}~\bibnamefont {Chen}},\ }\href {https://doi.org/10.1103/PhysRevLett.130.141401} {\bibfield  {journal} {\bibinfo  {journal} {Phys. Rev. Lett.}\ }\textbf {\bibinfo {volume} {130}},\ \bibinfo {pages} {141401} (\bibinfo {year} {2023})},\ \Eprint {https://arxiv.org/abs/2301.06705} {arXiv:2301.06705 [gr-qc]} \BibitemShut {NoStop}%
\bibitem [{\citenamefont {Nee}\ \emph {et~al.}(2023)\citenamefont {Nee}, \citenamefont {V{\"o}lkel},\ and\ \citenamefont {Pfeiffer}}]{Nee:2023osy}%
  \BibitemOpen
  \bibfield  {author} {\bibinfo {author} {\bibfnamefont {P.~J.}\ \bibnamefont {Nee}}, \bibinfo {author} {\bibfnamefont {S.~H.}\ \bibnamefont {V{\"o}lkel}},\ and\ \bibinfo {author} {\bibfnamefont {H.~P.}\ \bibnamefont {Pfeiffer}},\ }\href {https://doi.org/10.1103/PhysRevD.108.044032} {\bibfield  {journal} {\bibinfo  {journal} {Phys. Rev. D}\ }\textbf {\bibinfo {volume} {108}},\ \bibinfo {pages} {044032} (\bibinfo {year} {2023})},\ \Eprint {https://arxiv.org/abs/2302.06634} {arXiv:2302.06634 [gr-qc]} \BibitemShut {NoStop}%
\bibitem [{\citenamefont {Carullo}(2025)}]{Carullo:2025oms}%
  \BibitemOpen
  \bibfield  {author} {\bibinfo {author} {\bibfnamefont {G.}~\bibnamefont {Carullo}},\ }\href {https://doi.org/10.1007/s10714-025-03408-y} {\bibfield  {journal} {\bibinfo  {journal} {Gen. Relat. Gravit.}\ }\textbf {\bibinfo {volume} {57}},\ \bibinfo {pages} {76} (\bibinfo {year} {2025})}\BibitemShut {NoStop}%
\bibitem [{\citenamefont {{Capano}}(2023)}]{pykerr}%
  \BibitemOpen
  \bibfield  {author} {\bibinfo {author} {\bibfnamefont {C.}~\bibnamefont {{Capano}}},\ }\href {https://doi.org/10.5281/zenodo.10056495} {}\bibinfo {howpublished} {\href{https://github.com/cdcapano/pykerr}{github.com/cdcapano/pykerr}} (\bibinfo {year} {2023})\BibitemShut {NoStop}%
\bibitem [{\citenamefont {Kisil}\ and\ \citenamefont {Reid}(2019)}]{Kisil:2019cfm}%
  \BibitemOpen
  \bibfield  {author} {\bibinfo {author} {\bibfnamefont {V.~V.}\ \bibnamefont {Kisil}}\ and\ \bibinfo {author} {\bibfnamefont {J.}~\bibnamefont {Reid}},\ }in\ \href@noop {} {\emph {\bibinfo {booktitle} {Topics in Clifford Analysis: Special Volume in Honor of Wolfgang Spr{\"o}{\ss}ig}}}\ (\bibinfo  {publisher} {Springer},\ \bibinfo {year} {2019})\ pp.\ \bibinfo {pages} {313--330},\ \Eprint {https://arxiv.org/abs/1802.01864} {arXiv:1802.01864} \BibitemShut {NoStop}%
\bibitem [{\citenamefont {Mumford}\ \emph {et~al.}(2002)\citenamefont {Mumford}, \citenamefont {Series},\ and\ \citenamefont {Wright}}]{MumfordWright:2002}%
  \BibitemOpen
  \bibfield  {author} {\bibinfo {author} {\bibfnamefont {D.}~\bibnamefont {Mumford}}, \bibinfo {author} {\bibfnamefont {C.}~\bibnamefont {Series}},\ and\ \bibinfo {author} {\bibfnamefont {D.}~\bibnamefont {Wright}},\ }\href@noop {} {\emph {\bibinfo {title} {{Indra's Pearls: The Vision of Felix Klein}}}}\ (\bibinfo  {publisher} {Cambridge University Press},\ \bibinfo {year} {2002})\BibitemShut {NoStop}%
\bibitem [{\citenamefont {Cari{\~n}ena}\ and\ \citenamefont {Ramos}(1999)}]{Carinena:1998pun}%
  \BibitemOpen
  \bibfield  {author} {\bibinfo {author} {\bibfnamefont {J.~F.}\ \bibnamefont {Cari{\~n}ena}}\ and\ \bibinfo {author} {\bibfnamefont {A.}~\bibnamefont {Ramos}},\ }\href {https://doi.org/10.1142/S0217751X9900097X} {\bibfield  {journal} {\bibinfo  {journal} {Int. J. Mod. Phys. A}\ }\textbf {\bibinfo {volume} {14}},\ \bibinfo {pages} {1935} (\bibinfo {year} {1999})},\ \Eprint {https://arxiv.org/abs/math-ph/9810005} {arXiv:math-ph/9810005} \BibitemShut {NoStop}%
\bibitem [{\citenamefont {Strogatz}(1994)}]{Strogatz:1994}%
  \BibitemOpen
  \bibfield  {author} {\bibinfo {author} {\bibfnamefont {S.~H.}\ \bibnamefont {Strogatz}},\ }\href@noop {} {\emph {\bibinfo {title} {Nonlinear Dynamics and Chaos: With Applications to Physics, Biology, Chemistry, and Engineering}}}\ (\bibinfo  {publisher} {Addison-Wesley},\ \bibinfo {year} {1994})\BibitemShut {NoStop}%
\bibitem [{\citenamefont {Speagle}(2020)}]{Speagle:2019ivv}%
  \BibitemOpen
  \bibfield  {author} {\bibinfo {author} {\bibfnamefont {J.~S.}\ \bibnamefont {Speagle}},\ }\href {https://doi.org/10.1093/mnras/staa278} {\bibfield  {journal} {\bibinfo  {journal} {Mon. Not. R. Astron. Soc.}\ }\textbf {\bibinfo {volume} {493}},\ \bibinfo {pages} {3132} (\bibinfo {year} {2020})},\ \Eprint {https://arxiv.org/abs/1904.02180} {arXiv:1904.02180 [astro-ph.IM]} \BibitemShut {NoStop}%
\bibitem [{\citenamefont {{Stewart}}(1982)}]{1982RPPh...45..185S}%
  \BibitemOpen
  \bibfield  {author} {\bibinfo {author} {\bibfnamefont {I.}~\bibnamefont {{Stewart}}},\ }\href {https://doi.org/10.1088/0034-4885/45/2/002} {\bibfield  {journal} {\bibinfo  {journal} {Reports on Progress in Physics}\ }\textbf {\bibinfo {volume} {45}},\ \bibinfo {pages} {185} (\bibinfo {year} {1982})}\BibitemShut {NoStop}%
\bibitem [{\citenamefont {{Berry}}(1977)}]{1977JPhA...10.2083B}%
  \BibitemOpen
  \bibfield  {author} {\bibinfo {author} {\bibfnamefont {M.~V.}\ \bibnamefont {{Berry}}},\ }\href {https://doi.org/10.1088/0305-4470/10/12/016} {\bibfield  {journal} {\bibinfo  {journal} {Journal of Physics A Mathematical General}\ }\textbf {\bibinfo {volume} {10}},\ \bibinfo {pages} {2083} (\bibinfo {year} {1977})}\BibitemShut {NoStop}%
\bibitem [{\citenamefont {Jaramillo}\ \emph {et~al.}(2026)\citenamefont {Jaramillo}, \citenamefont {Al~Sheikh}, \citenamefont {Besson}, \citenamefont {Krishnan}, \citenamefont {Lenzi}, \citenamefont {Panosso~Macedo}, \citenamefont {Meneses-Rojas}, \citenamefont {Raffaelli}, \citenamefont {Sopuerta},\ and\ \citenamefont {Vitel}}]{Jaramillo:2025gsd}%
  \BibitemOpen
  \bibfield  {author} {\bibinfo {author} {\bibfnamefont {J.~L.}\ \bibnamefont {Jaramillo}}, \bibinfo {author} {\bibfnamefont {L.}~\bibnamefont {Al~Sheikh}}, \bibinfo {author} {\bibfnamefont {J.}~\bibnamefont {Besson}}, \bibinfo {author} {\bibfnamefont {B.}~\bibnamefont {Krishnan}}, \bibinfo {author} {\bibfnamefont {M.}~\bibnamefont {Lenzi}}, \bibinfo {author} {\bibfnamefont {R.}~\bibnamefont {Panosso~Macedo}}, \bibinfo {author} {\bibfnamefont {O.}~\bibnamefont {Meneses-Rojas}}, \bibinfo {author} {\bibfnamefont {B.}~\bibnamefont {Raffaelli}}, \bibinfo {author} {\bibfnamefont {C.~F.}\ \bibnamefont {Sopuerta}},\ and\ \bibinfo {author} {\bibfnamefont {C.}~\bibnamefont {Vitel}},\ }\href {https://doi.org/10.1088/1742-6596/3177/1/012009} {\bibfield  {journal} {\bibinfo  {journal} {J. Phys. Conf. Ser.}\ }\textbf {\bibinfo {volume} {3177}},\ \bibinfo {pages} {012009} (\bibinfo {year} {2026})},\ \Eprint {https://arxiv.org/abs/2511.22722} {arXiv:2511.22722 [gr-qc]} \BibitemShut {NoStop}%
\bibitem [{\citenamefont {Ribes~Metidieri}\ \emph {et~al.}(2026)\citenamefont {Ribes~Metidieri}, \citenamefont {Bonga}, \citenamefont {Krishnan},\ and\ \citenamefont {Jaramillo}}]{RibesMetidieri:2026tat}%
  \BibitemOpen
  \bibfield  {author} {\bibinfo {author} {\bibfnamefont {A.}~\bibnamefont {Ribes~Metidieri}}, \bibinfo {author} {\bibfnamefont {B.}~\bibnamefont {Bonga}}, \bibinfo {author} {\bibfnamefont {B.}~\bibnamefont {Krishnan}},\ and\ \bibinfo {author} {\bibfnamefont {J.~L.}\ \bibnamefont {Jaramillo}},\ }\href {https://doi.org/10.1103/5y8s-7kqp} {\bibfield  {journal} {\bibinfo  {journal} {Phys. Rev. D}\ }\textbf {\bibinfo {volume} {114}},\ \bibinfo {pages} {064084} (\bibinfo {year} {2026})},\ \Eprint {https://arxiv.org/abs/2606.13786} {arXiv:2606.13786} \BibitemShut {NoStop}%
\bibitem [{\citenamefont {Kakigi}\ \emph {et~al.}(1995)\citenamefont {Kakigi}, \citenamefont {Okamura},\ and\ \citenamefont {Fukuyama}}]{Kakigi:1995di}%
  \BibitemOpen
  \bibfield  {author} {\bibinfo {author} {\bibfnamefont {Y.}~\bibnamefont {Kakigi}}, \bibinfo {author} {\bibfnamefont {T.}~\bibnamefont {Okamura}},\ and\ \bibinfo {author} {\bibfnamefont {T.}~\bibnamefont {Fukuyama}},\ }\href {https://doi.org/10.1142/S0218271895000466} {\bibfield  {journal} {\bibinfo  {journal} {Int. J. Mod. Phys. D}\ }\textbf {\bibinfo {volume} {4}},\ \bibinfo {pages} {685} (\bibinfo {year} {1995})},\ \Eprint {https://arxiv.org/abs/astro-ph/9507075} {arXiv:astro-ph/9507075} \BibitemShut {NoStop}%
\bibitem [{\citenamefont {Loutrel}(2023)}]{Loutrel:2023rsl}%
  \BibitemOpen
  \bibfield  {author} {\bibinfo {author} {\bibfnamefont {N.}~\bibnamefont {Loutrel}},\ }\href {https://doi.org/10.1088/1361-6382/acf9d9} {\bibfield  {journal} {\bibinfo  {journal} {Class. Quantum Grav.}\ }\textbf {\bibinfo {volume} {40}},\ \bibinfo {pages} {215004} (\bibinfo {year} {2023})},\ \Eprint {https://arxiv.org/abs/2304.00836} {arXiv:2304.00836} \BibitemShut {NoStop}%
\bibitem [{\citenamefont {Boschini}\ \emph {et~al.}(2025)\citenamefont {Boschini}, \citenamefont {Loutrel}, \citenamefont {Gerosa},\ and\ \citenamefont {Fumagalli}}]{Boschini:2024scu}%
  \BibitemOpen
  \bibfield  {author} {\bibinfo {author} {\bibfnamefont {M.}~\bibnamefont {Boschini}}, \bibinfo {author} {\bibfnamefont {N.}~\bibnamefont {Loutrel}}, \bibinfo {author} {\bibfnamefont {D.}~\bibnamefont {Gerosa}},\ and\ \bibinfo {author} {\bibfnamefont {G.}~\bibnamefont {Fumagalli}},\ }\href {https://doi.org/10.1103/PhysRevD.111.024008} {\bibfield  {journal} {\bibinfo  {journal} {Phys. Rev. D}\ }\textbf {\bibinfo {volume} {111}},\ \bibinfo {pages} {024008} (\bibinfo {year} {2025})},\ \Eprint {https://arxiv.org/abs/2411.00098} {arXiv:2411.00098} \BibitemShut {NoStop}%
\bibitem [{\citenamefont {Whitney}(1955)}]{Whitney1955OnSO}%
  \BibitemOpen
  \bibfield  {author} {\bibinfo {author} {\bibfnamefont {H.}~\bibnamefont {Whitney}},\ }\href {https://api.semanticscholar.org/CorpusID:119995634} {\bibfield  {journal} {\bibinfo  {journal} {Annals of Mathematics}\ }\textbf {\bibinfo {volume} {62}},\ \bibinfo {pages} {370} (\bibinfo {year} {1955})}\BibitemShut {NoStop}%
\bibitem [{\citenamefont {Abbott}\ \emph {et~al.}(2016)\citenamefont {Abbott} \emph {et~al.}}]{LIGOScientific:2016aoc}%
  \BibitemOpen
  \bibfield  {author} {\bibinfo {author} {\bibfnamefont {B.~P.}\ \bibnamefont {Abbott}} \emph {et~al.} (\bibinfo {collaboration} {LIGO Scientific, Virgo}),\ }\href {https://doi.org/10.1103/PhysRevLett.116.061102} {\bibfield  {journal} {\bibinfo  {journal} {Phys. Rev. Lett.}\ }\textbf {\bibinfo {volume} {116}},\ \bibinfo {pages} {061102} (\bibinfo {year} {2016})},\ \Eprint {https://arxiv.org/abs/1602.03837} {arXiv:1602.03837 [gr-qc]} \BibitemShut {NoStop}%
\end{thebibliography}%
\clearpage
\section*{End Matter}

\begin{figure}[htp!]
    \centering
    \includegraphics[width=.985\columnwidth]{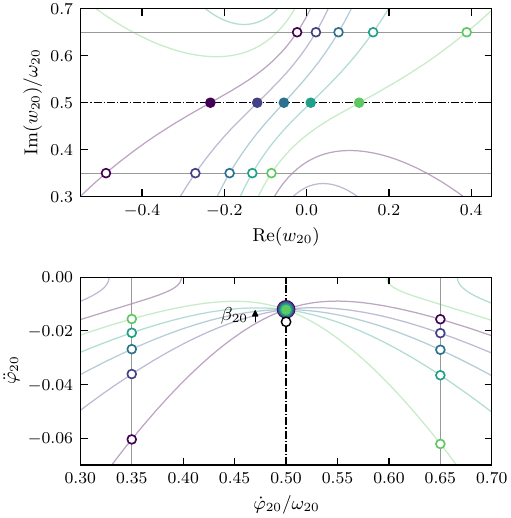}
    \caption{The projection $\Pi_{20}$: $w_{20} \mapsto (\dot{\varphi}_{20},\,\ddot{\varphi}_{20})$ for the model~\eqref{eq:model} with the \texttt{SXS:BBH:3994} QNM, $k_{\ell} = 4$, $\rho_{20} = 200$, and varying $\delta_{20}$. Filled points mark where each trajectory crosses $\mathcal{S}$ (dash-dotted). Although they individually differ in $\Re(w_{20})$, they all map onto the same crossing point at $\dot{\varphi}_{20} = \omega_{20}/2$. Open points mark the crossings of the neighboring lines, which remain spread out. The tail shifts the crossing point upward from its constant-tail value $-\omega_{20}/2\tau_{20}$ (open circle) by $-\omega_{20}\beta_{20}(t_{\times})/2$.}
    \label{fig:projection}
\end{figure}
\begin{figure}[htp!]
    \centering
    \includegraphics[width=.985\columnwidth]{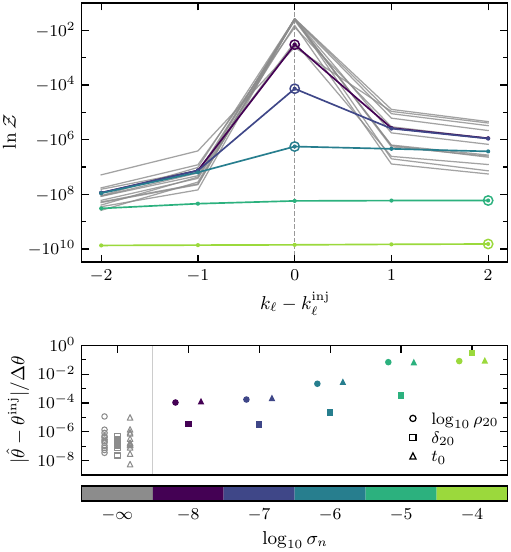}
    \caption{Injection study results for the $(2,\,0)$ mode. \textit{Top}: log-evidence $\ln\mathcal{Z}$ as a function of $k_{\ell}-k_{\ell}^{\rm inj}$, where $k_{\ell}^{\rm inj}$ is the injected value. Gray curves are the noiseless injections with $(\log_{10}\rho_{20},\,k_{\ell}) \in \{1,\,2,\,3,\,4\}\times\{4,\,5,\,6\}$, and colored curves add white noise of amplitude $\sigma_{n}$ at fixed $\log_{10}\rho_{20} = 2$ and $k_{\ell} = 4$. \textit{Bottom}: Absolute error of the posterior medians of $\log_{10}\rho_{20}$, $\delta_{20}$ and $t_{0}$ at the injected value $k_{\ell}^{\rm inj}$, normalized by the width $\Delta\theta$ of the corresponding prior.}
    \label{fig:injection_summary}
\end{figure}
%

\prlsec{Universal crossing behavior} The universality of the crossing point~\eqref{eq:crossing_tail} can be understood within the context of singularity theory~\cite{1982RPPh...45..185S,1977JPhA...10.2083B}, elements of which have found application in the universality of binary BH merger waveforms~\cite{Jaramillo:2025gsd,RibesMetidieri:2026tat}, to model features associated with caustics in gravitational wave lensing~\cite{Kakigi:1995di}, and to define orbital ~\cite{Loutrel:2023rsl,Boschini:2024scu}. 

The phase portrait $(\dot{\varphi}_{\ell m},\,\ddot{\varphi}_{\ell m})$ is a projection of the complex Riccati flow~\eqref{par:riccati}, given by the time-dependent map $\Pi_{\ell m}$: $w_{\ell m} \mapsto (\dot{\varphi}_{\ell m},\,\ddot{\varphi}_{\ell m})$, with $\ddot{\varphi}_{\ell m}=\Im[(\sigma_{\ell m}-w_{\ell m})(w_{\ell m}-\beta_{\ell m})]$. The singular structure of the phase portrait follows from the Jacobian determinant of the projection map
\begin{equation}\label{eq:jacobian}
   \det\Pi_{\ell m}=-(\omega_{\ell m}-2\dot{\varphi}_{\ell m}) \, ,
\end{equation}
which vanishes on the line $\mathcal{S}$: $\dot{\varphi}_{\ell m} = \omega_{\ell m}/2$. As noted above Eq.~\eqref{eq:crossing_tail}, $\Re(w_{\ell m})$ enters $\ddot{\varphi}_{\ell m}$ only through the coefficient $\omega_{\ell m} - 2\dot{\varphi}_{\ell m}$, so on $\mathcal{S}$ the phase portrait no longer depends on the amplitude decay rate, and $\Pi_{\ell m}$ collapses the whole line onto the single point $\left(\omega_{\ell m}/2,\,-\omega_{\ell m}[1/\tau_{\ell m}+\beta_{\ell m}(t)]/2\right)$, as seen in Fig.~\ref{fig:projection}. Every half-frequency crossing lands on this point through the projection map, so Eq.~\eqref{eq:crossing_tail} holds exactly once $- k_{\ell}/(t_{\times} - t_{0})$ is replaced by $\beta_{\ell m}(t_{\times})$, while $\rho_{\ell m}$ and $\delta_{\ell m}$ only influence $t_{\times}$. As evident from Fig.~\ref{fig:spiral-contour}, the bands for different $\rho_{\ell m}$ all cross $\mathcal{S}$ within a short segment set by $\beta_{\ell m}(t_{\times})$, which shrinks to a single point for a constant tail component.

This singularity is not one of the generic singularities of planar maps, like a fold or a cusp~\cite{Whitney1955OnSO}, which are structurally stable and send the singular set onto a curve, never onto a point. Here the degenerate direction is $\Re(w_{\ell m})$, which runs along $\mathcal{S}$ everywhere, so the whole line is mapped onto a point. 


\prlsec{Injection Study} We validate the inference pipeline on $(2,\,0)$ injection data processed exactly as the NR data. The injections follow Eq.~\eqref{eq:model} with $\mathscr{N}_{20} = 1$ and the $(2,\,0)$ QNM of a remnant with $M_{f} = 0.95M$ and $\chi_{f} = 0.69$ (GW150914-like~\cite{LIGOScientific:2016aoc}) on $t \in [35,\,400]M$, and $(\log_{10}\rho_{20},\,k_{\ell}) \in \{1,\,2,\,3,\,4\}\times\{4,\,5,\,6\}$. For each injection, we run the sampler at each integer $k_{\ell} \in \{k_{\ell}^{\rm inj}-2,\dots,k_{\ell}^{\rm inj}+2\}$ with $(\log_{10}\rho_{20},\,\delta_{20},\,t_{0})$ free, using the likelihood, weights, and priors of the main text, and select $k_{\ell}$ by maximum evidence. All injections recover the injected $k_{\ell}$ (Fig.~\ref{fig:injection_summary}), and the posterior medians reproduce the injected parameters well.

To test robustness to numerical error, we add white Gaussian noise $\sigma_{n}n_{i}$, $n_{i} \sim \mathcal{N}(0,1)$ to $\psi_{20}$ with different amplitudes $\sigma_{n}$. Noisy data are smoothed with a Gaussian of width $1 M$ before differentiation, as for the \texttt{CCM} waveforms considered in the main text. The tail plateau is resolved for $\sigma_{n}\leq10^{-6}$, and the preferred $k_\ell$ is no longer recovered at $\sigma_n \geq 10^{-5}$. At larger noise relative to the tail, the sampler rails $t_{0}$ toward the upper edge of the prior. 

\end{document}